\documentclass[%
 reprint,
superscriptaddress,
 amsmath,amssymb,
 aps,
 pra,
longbibliography,
showkeys,
]{revtex4-2}

\usepackage{graphicx}
\usepackage{bm}
\usepackage{amsmath}
\usepackage{amssymb}
\usepackage{physics}
\usepackage{xcolor}
\usepackage{booktabs}
\usepackage{multirow}
\usepackage{upgreek}
\usepackage{placeins}
\usepackage{booktabs, 
            multirow, threeparttable}   
\newcommand{\bb}{\mathbf}
\newcommand{\ee}{e}

\begin{document}

%\title{Dispersive optical forces in dielectric media and their consequences for stimulated Brillouin scattering}

%\title{Dispersive corrections to optical stress forces in low-loss dielectrics and their impact on stimulated Brillouin scattering}

%\title{Dispersive optical forces in dielectric media}

\title{Dispersive optical stress forces in low-loss dielectric fluids}
%\title{Optical forces in dispersive dielectric media: microscopic foundations and implications for electrostriction and Brillouin scattering}
%\title{Dispersive corrections to electrostriction and interface radiation pressure in isotropic dielectrics}
%\title{Dispersive corrections to optical stress forces in low-loss dielectrics}

\author{B. Anghinoni}
\email{brunoanghinoni@gmail.com}
\affiliation{Department of Physics, Universidade Estadual
            de Maring\'a, Maring\'a, PR 87020-900, Brazil}
\affiliation{University of Namur, Department of Physics \& Namur Institute of Structured Materials,              Rue de Bruxelles 61, 5000 Namur, Belgium} 

\author{M. Partanen}
\affiliation{Department of Electronics and Nanoengineering, Aalto               University, 00076               Aalto, Finland}
             
\author{M. Lobet}
\affiliation{University of Namur, Department of Physics \& Namur Institute of Structured Materials,              Rue de Bruxelles 61, 5000 Namur, Belgium}     

\author{V. Stummer}
\affiliation{Photonics Institute, Technische Universit\"at Wien,
            Gusshausstrasse 27/387, Vienna, 1040, Austria}

\author{A. Baltuška}
\affiliation{Photonics Institute, Technische Universit\"at Wien,
            Gusshausstrasse 27/387, Vienna, 1040, Austria}

\author{B. Lendl}
\affiliation{Institute of Chemical Technologies and
             Analytics, Technische Universit\"at Wien,
             Getreidemarkt 9/164, Vienna, 1040, Austria}

\author{N. G. C. Astrath}
\email{ngcastrath@uem.br}
\affiliation{Department of Physics, Universidade Estadual
             de Maring\'a, Maring\'a, PR 87020-900, Brazil}
\affiliation{Institute of Chemical Technologies and
             Analytics, Technische Universit\"at Wien,
             Getreidemarkt 9/164, Vienna, 1040, Austria}

%\date{\today}

% ============================================================

\begin{abstract}
We investigate optical stress forces in temporally dispersive, low-loss dielectric fluids by using a microscopic model of driven electric dipoles. Employing an on-shell Lagrangian/Hamiltonian formalism, it is shown that, contrary to an earlier macroscopic approach [Phys. Rev. B \textbf{91}, 214102 (2015)], under external optical excitation not all of the stored Brillouin energy can perform work on the deforming material. Specifically, a portion of this energy is stored in the internal oscillator coordinates. %, which do not affect the optically-induced stress forces. 
The theory is compared to some earlier experimental works from the literature, %to existing photo-induced lens measurements in transparent liquids [Sci. Rep. \textbf{14}, 5595 (2024)], 
with good agreement achieved. The presented theory further advances our understanding of optical forces, clarifying the role of temporal dispersion and providing a broader description of the associated light-matter coupling. 

% whose resonance frequency depends on the material density. By deriving the mechanical response from the cycle-averaged Lagrangian and the principle of virtual work, we obtain a bulk electrostrictive force governed by the density derivative of the dielectric permittivity. We then examine its relation to an alternative prescription based on the density variation of the Brillouin stored energy, which introduces an additional frequency-dependent contribution. The microscopic energy balance reveals that, in a dispersive medium, the variation of the stored oscillator energy is generally distinct from the mechanical work associated with the density change. This distinction highlights the importance of specifying both the thermodynamic constraint on the material and the optical-source conditions under which the mechanical response is evaluated. We further show how density-dependent shifts of optical resonances, characterized by a Grüneisen parameter, can substantially modify the electrostrictive response and its frequency dependence. A comparison using water as an isotropic material benchmark provides a quantitative assessment of the competing descriptions. Our results clarify the physical assumptions underlying different formulations of dispersive electrostriction and provide a basis for their assessment in transparent photonic media.
\end{abstract}

%\keywords{Optical forces, dispersion, electrostriction, radiation pressure, Brillouin energy}

\maketitle

\section{Introduction}\label{sec:intro}
Controlling optical forces in matter under laser illumination is of interest for a broad class of light-matter interaction applications, such as photoacoustics~\cite{Tam1986}, optical trapping~\cite{Ashkin1986}, and cavity optomechanics~\cite{Aspelmeyer2014}. % and laser-induced ultrasound~\cite{Nelson1982}. 
%optomechanics~\cite{Eichenfield2009,Favero2009,Kippenberg2005,Kippenberg2008,Safavi-Naeini2011,Aspelmeyer2014}, also finding applications in photonics~\cite{Wiederhecker2009,Li2008}, waveguides~\cite{Rakich2010,Pernice2009,Wang2016,Roels2009}, signal processing~\cite{Rosenberg2009,Tao2012,Deotare2012,Marpaung2019} and actuation devices~\cite{VanThourhout2010,Cai2012,Lin2009,Eggleton2019}. 
Describing these forces precisely in both space and time is, however, a subtle problem closely linked to the ongoing Abraham-Minkowski debate on photonic momentum transfer in matter~\cite{Milonni2010,Barnett2010,Anghinoni2022,Partanen2017}. Theoretical investigations of optical forces acting on dispersive media have been reported in both classical and quantum regimes~\cite{Mansuripur2005,Bradshaw2010,Garrison2004,Dewar1977,Jones1978b,Philbin2011,Loudon2004,Partanen2021,Smith2015}. However, the majority of these works treated only the force component related to linear momentum transfer. In continuous media, optically-induced stress forces also occur~\cite{LL}, being typically the dominant mechanical effect in transparent dielectrics for excitation pulses longer than a few picoseconds~\cite{Anghinoni2025}. In this context, stress forces are composed of a bulk term, known as electrostriction~\cite{Partanen2023} (or as gradient force), and a complementary surface term, corresponding to the radiation pressure at interfaces~\cite{Anghinoni2023}. While the non-dispersive version of both these stress responses are relatively well-established~\cite{Partanen2023,Astrath2024}, the extension of electrostriction to temporally dispersive media remains less settled. 

Distinct works have addressed specific aspects of this problem, but their results are not straightforward to reconcile. At the microscopic level, Bradshaw \textit{et al.}~\cite{Bradshaw2010} considered the Lorentz force acting on polarizable dipoles with frequency-dependent polarizability. Their treatment identifies a dispersive contribution to the momentum transferred by optical pulses, whereas the gradient-force term retains its usual polarizability dependence. At the macroscopic level, Smith \textit{et al.}~\cite{Smith2015} derived a dispersive electrostrictive coefficient with an additional, explicitly frequency-dependent contribution to the conventional electrostrictive coefficient by identifying the density-induced variation of the Brillouin energy with mechanical work. % More specifically, this result is obtained by identifying the density-induced variation of the Brillouin energy with mechanical work, under an isothermal assumption. The thermodynamic status of this identification deserves further examination, as in this case %for a reversible isothermal deformation, the mechanical work of an equilibrium material subsystem is associated with the Helmholtz free-energy variation, whereas the Brillouin expression describes stored optical energy. 
%the work exchanged with the optical source must also be accounted for. 
Although the application considered in Ref.~\cite{Smith2015} concerns solid composite metamaterials, the electrostrictive prescription derived therein is based on the density dependence of the Brillouin energy under hydrostatic, isothermal compression, with shear stresses neglected. The resulting density-dependent coupling is therefore also relevant to fluids, where the scalar density response provides a natural setting to examine this approach without the additional complications associated with elastic anisotropy in solids. %Accordingly, the present work focuses on low-loss dielectric fluids, allowing us to isolate the bulk density-mediated contribution and investigate its relation to the mechanical work under externally prescribed optical excitation. %before the two quantities can be identified. 
A related, but distinct, role of dispersion has been established for radiation pressure in optical waveguides. In particular, waveguide dispersion provides a scaling relation for the boundary forces generated by radiation pressure~\cite{Rakich2011}. This geometric contribution concerns the coupling of optical modes to moving boundaries and should not be conflated with the density-dependent bulk electrostriction.

The aforementioned different approaches leave open how the microscopic force on dispersive dipoles connects to the macroscopic mechanical response of a dielectric fluid. %, and under which thermodynamic and optical-source constraints the Brillouin energy can indeed be directly related to work. 
In this work, we address this issue using a microscopic Lagrangian model of driven electric dipoles. We derive the corresponding macroscopic bulk force density %by allowing the dipole resonance to depend on the local material density, 
and then compare the resulting coupling with that obtained from the density variation of the Brillouin energy. %In particular, it is shown that, for dispersive media under external fields, the Brillouin energy does not represent the work done by the optical forces to deform the media. 
This comparison makes explicit the limitations underlying the latter approach for describing optical forces and provides a framework for assessing the mechanical role of temporal dispersion. %A possible experimental distinction of the two theoretical approaches is also presented, where   

This work is organized as follows. In Section II the optical force is derived from a microscopic dipolar model and from the macroscopic approach from Ref.~\cite{Smith2015}. Radiation pressure is also described. In Section III the energy exchange between the source, the dipoles, and the work available are presented, comparing the two force models under energy conservation requirements. In Section IV, the two models are distinguished based on earlier electrostriction-related-measurements reported in the literature. Section V discusses the main aspects of the work, while, at last, conclusions are drawn in Section VI. % Section~\ref{sec:force} derives the dispersive optical force. Section~\ref{sec:SBS} analyzes how the SBS coupling is altered, with some quantitative examples for typical photonic materials. Section~\ref{sec:water} presents a proposal for experimental validation of the theory via multi-wavelength Brillouin spectroscopy in water. Section~\ref{sec:discussion} discusses the results, with a comparison to prior works and connections to photoelasticity and optomechanics. Section~\ref{sec:conclusions} draws the conclusions.

% ============================================================
\section{Optical Stresses in Dispersive Media}\label{sec:force}
% ============================================================

We consider a linear, isotropic, low-loss, and nonmagnetic dielectric fluid subjected to a monochromatic optical field. The electric and magnetic induction fields are written, respectively, using the convention $\mathbf E(\mathbf r,t)=\operatorname{Re}\left[       \mathbf E_0(\mathbf r)e^{-i\omega t}   \right]$ and $\mathbf B(\mathbf r,t)=\operatorname{Re}\left[       \mathbf B_0(\mathbf r)e^{-i\omega t}   \right]$, which are generically valid for both micro- and macroscopic fields in the following derivations. The mechanical deformation is assumed to vary slowly compared with the optical period, such that, at mechanical timescale, the internal dipole degrees of freedom follow their instantaneous steady-state response. %The optical field is given in the laboratory frame. The consequences of this constraint for the energy exchange with the optical source are examined in Sec.~\ref{sec:energy_exchange}.

\subsection{Microscopic dipole model}
\label{sec:microscopic}

We describe a material unit in terms of its center-of-mass coordinate $\mathbf R$ and internal dipole coordinate $\mathbf x$. The restoring force is modeled by an isotropic harmonic potential whose resonance frequency is $\omega_0$. Within the electric-dipole approximation, the microscopic Lagrangian is~\cite{Horsley2006}
\begin{align}
    L={}&
    \frac{M}{2}|\dot{\mathbf R}|^2
    +\frac{m}{2}|\dot{\mathbf x}|^2
    -\frac{m}{2}\omega_0^2|\mathbf x|^2
    \nonumber\\
    &+
    q\mathbf x\cdot
    \left[
        \mathbf E_{\mathrm{loc}}(\mathbf R,t)
        +\dot{\mathbf R}\times\mathbf B_{\mathrm{loc}}(\mathbf R,t)
    \right],
    \label{eq:microscopic_lagrangian}
\end{align}
where $M$ and $m$ are the center-of-mass and effective internal masses, respectively, and $q$ is the effective charge. The fields in the above equation are the local fields interacting with the dipole, which contain both the microscopic contribution due to the neighboring dipoles and the external sources~\cite{Jackson1999}. Such fields are not treated as dynamical variables in this description.

To leading order in the center-of-mass velocity, the internal oscillator equation is
\begin{equation}
    m\ddot{\mathbf x}
    +m\omega_0^2\mathbf x
    =q\mathbf E_{\mathrm{loc}}.
    \label{eq:oscillator_eom}
\end{equation}
For a monochromatic excitation, the steady-state solution is $\mathbf x(t)    =
    \operatorname{Re}\left[\mathbf x_0e^{-i\omega t}\right]$, with 
\begin{equation}
        \mathbf x_0
    =
    \frac{q}{m(\omega_0^2-\omega^2)}\mathbf E_{0,\mathrm{loc}}.
    \label{eq:oscillator_solution}
\end{equation}
The induced dipole moment $\bb p=q\bb x$ is therefore related to the optical field through $ \mathbf p     =    \alpha(\omega)\mathbf E_{\mathrm{loc}}$, where the electric polarizability is
\begin{equation}
    \alpha(\omega)
    =
    \frac{q^2}{m(\omega_0^2-\omega^2)}.
    \label{eq:lorentz_polarizability}
\end{equation}
Thus, we see that temporal dispersion arises naturally from the dynamics of the internal degree of freedom, without the necessity of extra assumptions. %while its density dependence is inherited from the variation of the oscillator resonance with the material state.

Substituting the steady-state oscillator solution into the Lagrangian, we get
\begin{align}
     L=    \frac{M}{2}|\dot{\mathbf R}|^2
+\frac{1}{2}\bb p\cdot\mathbf E_{\mathrm{loc}}-\dot{\bb R}\cdot\bb p\times\bb B_{\mathrm{loc}}
    \label{eq:averaged_dipole_lagrangian}
\end{align}
 %In the second equality, we used the steady-state oscillator equation, $q\mathbf E_0=m(\omega_0^2-\omega^2)\mathbf x_0$.
%This effective Lagrangian provides the starting point for the continuum force derivation.
The force on the dipole center of mass then follows from the Euler-Lagrange equations related to $\bb R$, yielding 
\begin{equation}
    \mathbf F
    = M  {\ddot {\bb R}} =
    \frac{1}{2}\nabla(\mathbf p\cdot\mathbf E_{\mathrm{loc}})
    +\frac{\partial}{\partial t}(\mathbf p\times\mathbf B_{\mathrm{loc}}).
    \label{eq:dipole_lorentz_force}
\end{equation}
This is a standard result, valid in both non-dispersive and dispersive regimes~\cite{Milonni2010}. % as dispersion is included only implicitly through the frequency dependence of $\bb p$. 
The first term describes the dipole-gradient contribution, whereas the second accounts for momentum transfer through the velocity-dependent Röntgen interaction~\cite{Stenholm1986}. 

Inclusion of first-order dispersion leads to the response of $\bb p$ as~\cite{Bradshaw2010} 
\begin{equation}
    \bb p(t) =\left[\alpha(\omega)\mathbf E_{0,\mathrm{loc}}+i\omega\alpha'(\omega)\frac{\partial \bb E_{0,\mathrm{loc}}}{\partial t}\right]\ee^{-i\omega t},  
\end{equation}
where $\alpha'(\omega)=\partial \alpha/\partial\omega$ and $\bb E_{0,\mathrm{loc}}$, which is the envelope of the local field, must be given at the dipole's center-of-mass position. As further shown in Ref.~\cite{Bradshaw2010}, after calculating the cycle-averaged force only the momentum term is affected by the inclusion of first-order temporal dispersion, with the gradient force remaining unaltered. The momentum term, however, still vanishes for monochromatic excitation.%The density-mediated response in Eq.~\eqref{eq:averaged_density_force} represents a distinct mechanical contribution.

\subsection{Continuum force density}
We now consider a continuum composed of the microscopic units described above. To obtain the optical force density, the microscopic variables must be related to their macroscopic counterparts. %Before such homogenization, however, it is important to notice one essential particularity in the derivation. %The linear relation between $\bb p$ and $\bb E$ is known to be valid if $\bb E$ denotes the local, microscopic field surround the dipole~\cite{Jackson1999}. This field has the contribution of both the neighboring dipoles and the external source. However, 
%In bulk media, the pairwise sum of the force between two interacting dipoles vanishes identically due to Newton's third law of motion. Indeed, near material interfaces such balance can not occur because the microscopic elements are generally different -- giving rise to the well-known surface tension in condensed matter samples.
%Consequently, 
For the specific purpose of deriving the macroscopic optical force density in bulk media, %only the external field must be retained in the induced dipole equation. Effectively, in this context 
%the homogenization of the microscopic dipolar response is more conveniently given in the independent-dipole approximation with 
an effective polarizability $\alpha_{\mathrm{eff}}$ can be introduced. Such polarizability already contains the effects of the surrounding dipoles to $\bb p$, so that the dipolar response can be given solely in terms of the external field. We then adopt an effective-dipole homogenization of the form
%so that the %Within the independent-dipole approximation, the homogenized 
%the polarizability is connected to the relative permittivity $\varepsilon_r$ by~\cite{Jackson1999}
\begin{equation}
    \varepsilon_r
    =
    1+\frac{N\alpha_{\mathrm{eff}}}{\varepsilon_0},
    \label{eq:isotropic_permittivity}
\end{equation}
where $\varepsilon_0$ denotes the vacuum permittivity, $N$ the number of dipoles per unit volume and $\varepsilon_r$ the relative permittivity. Here, $\varepsilon_r$ represents the experimental value, which naturally already encompasses the effects of the neighboring dipoles in the medium response. %Mathematically, this is justified by the presence of $\alpha_{\mathrm{eff}}$ in Eq.~\eqref{eq:isotropic_permittivity}, with 
The macroscopic polarization field then follows as its conventional constitutive form in linear media, namely, $\bb P= \varepsilon_0(\varepsilon_\mathrm r-1) \bb E$. %Thus, local field effects are implicitly contained in the effective constitutive parameter $\varepsilon_\mathrm r$.
%Notice that this result does not imply that local-field effects are negligible. In fact, they can produce observable effects in optical forces under static and quasi-static excitation regimes, which will be discussed later.

Equations~\eqref{eq:dipole_lorentz_force} and~\eqref{eq:isotropic_permittivity}, along with $\bb P$, allow us to write the optical force density for homogeneous regions under monochromatic excitation simply as~\cite{Astrath2024} 
% as~\cite{Astrath2024} 
% \begin{equation}\label{eq:f}
%     \bb f = \frac{1}{2}\nabla(\bb P \cdot \bb E)+ \frac{\partial }{\partial t}(\bb P \times \bb B),
% \end{equation}
% where $\bb P = \varepsilon_0(\varepsilon_r-1)\bb E$ is the electric polarization field. From now on, $\bb E$ and $\bb B$ shall denote the external fields. Thus, $\bb P$ in the above equation is the polarization appropriate for the force density calculations -- i.e., given in terms of external fields only. Dispersion effects are now contained, only implicitly, in $\bb P$ through $\varepsilon_r$.

% For monochromatic fields, the last-term of Eq.~\eqref{eq:f} vanishes, so that the time-averaged force density in homogeneous media reads
\begin{equation}\label{eq:ff}
    \langle \bb f \rangle =\frac{\varepsilon_0(\varepsilon_r-1)}{4}\nabla|\bb E_0|^2,
\end{equation}
where $\bb E_0$ is the envelope of the external field. From now on, $\bb E$ and $\bb B$ shall denote the external fields, unless otherwise stated.

\subsection{Force on a deformable body}

The above force will generally deform the initially homogeneous medium, leading to variations in the local stress which, in turn, can affect $\varepsilon_r$. Here, for simplicity we consider only local optically-induced pressure effects that change the local mass density $\rho$. %Accordingly, the constitutive response is assumed to depend locally on the optical frequency and mass density, (\varepsilon_r=\varepsilon_r(\omega,\rho)), without introducing an independent coupling to deviatoric strain or shear deformation. This approximation does not imply the absence of shear stresses in the liquid: viscous shear stresses may arise during the subsequent fluid motion and are accounted for in the hydrodynamic description of the material response. They are distinct from the density-dependent optical coupling derived here. 

%Shear stresses are therefore not taken into account in the scalar model developed, as they do not affect the main discussions and conclusions of this work.

\begin{figure}[htb]
    \centering
    \includegraphics[width=0.7\linewidth]{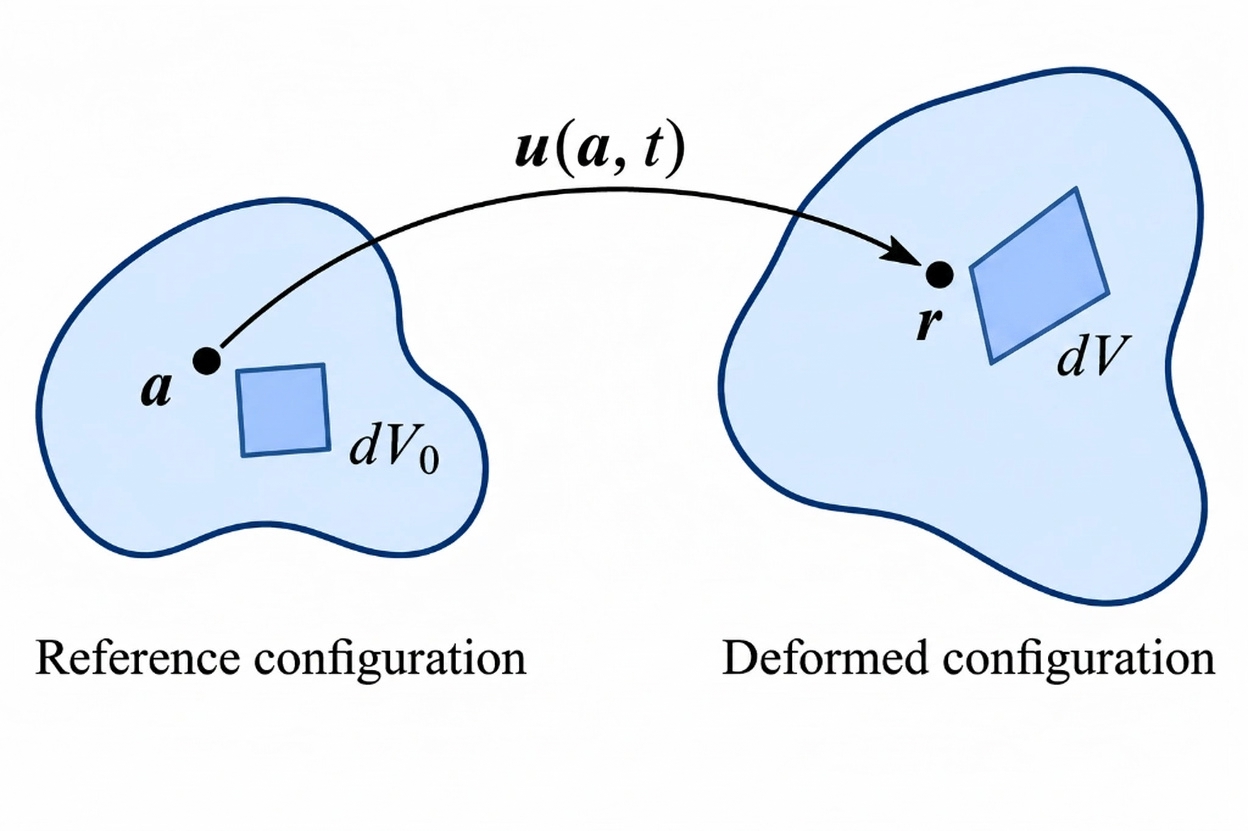}
    \caption{Material deformation due to the action of the optical force, where a reference position $\bb a$ is displaced by $\bb u(\bb a,t)$, yielding the position $\bb r=\bb a+\bb u(\bb a,t)$ in the deformed configuration. The volume elements are $d V_0$ and $d V$ in the reference and deformed configurations, respectively, related by the Jacobian of the coordinate transformation, $J$, as $dV = J dV_0$.}
    \label{fig:def}
\end{figure}

Let $\mathbf a$ denote the reference position of a material element, displaced to $\mathbf r=\mathbf a+\mathbf u(\mathbf a,t)$ (see Figure~\ref{fig:def}). The macroscopic time-averaged Lagrangian density related to the reference volume in this case is%is the continuum version of Eq.~\eqref{eq:averaged_dipole_lagrangian}, which in our case is
\begin{equation}\label{eq:L0}
    \mathcal L_0 = J\frac{\varepsilon_0(\varepsilon_\mathrm r(\rho)-1)}{4}|\bb E_0(\bb a+\bb u(\bb a,t))|^2.
\end{equation} 
where $J = \mathrm{det} [\partial \bb r/\partial \bb a]$ is the Jacobian related to the deformation and $\varepsilon_\mathrm r$ can now depend on $\rho$ as well.

The optical force acting on the deformable medium can be obtained from the virtual work associated with a variation of its material configuration. Within the fixed-field approximation adopted here, the effective Lagrangian does not depend on the material velocity, and its first variation with respect to the displacement field gives the corresponding virtual work. We therefore write~\cite{Goldstein2002}
\begin{equation}
\delta W_{\mathrm{opt}}
=
\int_{V_0}\delta_{\mathbf u}\mathcal L_0\,dV_0, 
\end{equation}
where $V_0$ denotes the undeformed material volume. Expanding this equation, we get 
% The optical force acting on the deforming media can be obtained from the virtual work associated with $\bb u$ as $\delta W=\int_{V_0}\delta\mathcal L_0\,dV_0$, with $V_0$ being the undeformed material volume. Expanding this equation, we get 
%$. 

\begin{align}
    \delta W=
    \frac{\varepsilon_0}{4}\int_{V_0}
    \left\{
        [(\varepsilon_\mathrm r(\rho)-1)][\nabla_0 |\bb E_0|^2\cdot\delta\mathbf u+|\bb E_0|^2\delta J] \right.\nonumber\\
        \left.+        \left(\frac{\partial\varepsilon_\mathrm r}{\partial\rho}\right)
        |\bb E_0|^2\delta \rho
    \right\}dV_0,
    \label{eq:optical_virtual_work}
\end{align}
where $\nabla_0$ denotes differentiation with respect to the undeformed coordinates. %The first term accounts for the change in optical intensity sampled by the displaced material element, whereas the second arises from the density dependence of its polarizability.

For a small deformations due to a displacement $\bb u$, mass conservation gives
\begin{equation}
    \delta\rho
    =
    -\rho\nabla_0\cdot\delta\mathbf u,
    \label{eq:density_variation}
\end{equation}
while $J \approx 1+ \nabla_0\cdot\bb u$, so that $\delta J \approx \nabla_0\cdot\delta\bb u$. Plugging these results into Eq.~\eqref{eq:optical_virtual_work} and integrating the terms proportional to $\nabla_0\cdot \delta \bb u$ by parts, we obtain, apart from surface terms,
\begin{eqnarray}    
    \delta W
    =\frac{\varepsilon_0}{4}\int_{V_0}
     \rho \frac{\partial \varepsilon_\mathrm r}{\partial \rho}\nabla_0|\bb E_0|^2\cdot\delta\mathbf u\,dV_0.
    \label{eq:optical_virtual_work_integrated}
\end{eqnarray}
% &-
%     \frac{1}{4}
%     \oint_{\partial V_0}
%     N_0\rho
%     \left(\frac{\partial\alpha}{\partial\rho}\right)_{\omega,X}
%     I_E\,\delta\mathbf u\cdot\mathbf n\,dS_0.
%\end{align}
For virtual displacements vanishing at the boundary, comparison with $\delta W=  \int_{V_0}
    \langle \bb f_\mathrm d \rangle\cdot\delta\mathbf u\,dV_0
$
identifies the bulk optical force density acting on a deformable body as
\begin{equation}
    \langle \bb f_\mathrm d \rangle
    = \frac{\varepsilon_0}{4}\rho \frac{\partial \varepsilon_\mathrm r}{\partial \rho}\nabla_0|\bb E_0|^2.
    \label{eq:continuum_force_general}
\end{equation}
% For a homogeneous equilibrium medium, evaluated in the undeformed configuration, this reduces to
% \begin{equation}
%     \bb f_\mathrm d
%     =
%     \frac{N}{4}
%     \left[
%         \alpha+
%         \rho\left(\frac{\partial\alpha}{\partial\rho}\right)_{\omega,X}
%     \right]
%     \nabla|\mathbf E_0|^2,
%     \label{eq:isotropic_force}
% \end{equation}
% where $N$ is the equilibrium number density. The first contribution is the usual dipole-gradient force, while the second accounts for the density dependence of the dipole polarizability.

The equation above can consequently be expressed as $\langle \bb f_\mathrm d \rangle=(\varepsilon_0/4)\gamma \nabla_0|\mathbf E_0|^2$, where
\begin{equation}    
    \gamma
    =
    \rho\left(\frac{\partial\varepsilon_r}{\partial\rho}\right)_{\omega,X}.    
    \label{eq:isotropic_electrostriction}
\end{equation}
%Here, $X$ denotes the thermodynamical variable to be held fixed -- temperature ($X=T$) for subsonic excitation and entropy ($X=S$) for hypersonic excitation. 
Here, $X$ specifies the thermodynamic constraint associated with the density response: temperature $T$ for static or quasistatic components and entropy $S$ for propagating acoustic components. This is the conventional density-dependent electrostrictive force~\cite{LL}, obtained here directly from the fixed-field microscopic Lagrangian. Notice there are no explicit frequency-dependent terms. 
Also, observe that whenever $N$ is proportional to $\rho$, the prefactor $\rho (\partial \varepsilon_\mathrm r/\partial \rho)$ is equal to $(\varepsilon_\mathrm r-1)$, %if we take the independent-dipole model seen in Eq.~\eqref{eq:isotropic_permittivity}, 
which leads to equal force densities for both rigid and deformable bodies. %Indeed, this is equivalent to taking the independent-dipole approximation.
Further discussion on this will be carried out later.

\subsection{Comparison with the Brillouin-energy-based approach}
\label{sec:brillouin_comparison}

For a low-loss dispersive dielectric, the optical energy stored in the system is given by the well-known Brillouin formula~\cite{Brillouin1921,Jackson1999}. The 
electric contribution to the cycle-averaged Brillouin energy density is
\begin{equation}
    u_{\mathrm B}^{(E)}
    =
    \frac{\varepsilon_0}{4}
    \frac{\partial(\omega\varepsilon_r)}{\partial\omega}
    |\mathbf E_0|^2.
    \label{eq:brillouin_electric_energy}
\end{equation}
% Within the independent-dipole model, the material oscillator contribution to this energy is
% \begin{equation}
%     u_{\mathrm B,\mathrm{osc}}
%     =
%     \frac{N}{4}
%     \frac{\partial(\omega\alpha)}{\partial\omega}
%     |\mathbf E_0|^2,
%     \label{eq:brillouin_oscillator_energy}
% \end{equation}
% where $N$ is the number density in the current configuration. The remaining vacuum contribution is independent of the material density.

It is tempting to identify the density variation of this stored energy with mechanical work, as done in the macroscopic approach by Smith \textit{et al}.~\cite{Smith2015}. In this case, the corresponding force density for a homogeneous medium follows directly as
\begin{equation}
    \langle \mathbf f_{\mathrm B} \rangle
    =
    \frac{\varepsilon_0}{4}\gamma_{\mathrm B}
    \nabla_0|\mathbf E_0|^2,
    \label{eq:brillouin_force}
\end{equation}
where the electrostrictive coefficient is
%%If the density variation of the Brillouin stored energy is identified with mechanical work, as done in Ref.~\cite{Smith2015}, the resulting electrostrictive coefficient is
\begin{equation}
    \gamma_{\mathrm B}
    =
    \rho
    \left(
        \frac{\partial^2(\omega\varepsilon_r)}
        {\partial\rho\,\partial\omega}
    \right)_X.
    \label{eq:brillouin_coupling}
\end{equation}
% Using the definition of the conventional coefficient in Eq.~\eqref{eq:thermodynamic_electrostriction}, this can be written as
% \begin{equation}
%        \gamma_{\mathrm B,X}
%     =
%     \gamma_X+
%     \omega\left(\frac{\partial\gamma_X}{\partial\omega}\right)_{\rho,X}.    
%     \label{eq:brillouin_extra_term}
% \end{equation}
% The corresponding force prescription for a homogeneous medium is
% \begin{equation}
%     \mathbf f_{\mathrm B}
%     =
%     \frac{\varepsilon_0}{4}\gamma_{\mathrm B,X}
%     \nabla|\mathbf E_0|^2.
%     \label{eq:brillouin_force}
% \end{equation}
% For the isothermal assumption, one sets $X=T$ in Eq.~\eqref{eq:brillouin_coupling}. This is the additional dispersive contribution obtained by Smith \textit{et al.}~\cite{Smith2015}.

Using the definition of the conventional coefficient in Eq.~\eqref{eq:isotropic_electrostriction}, the difference between the two results is therefore
\begin{equation}
        \gamma_{\mathrm B}-\gamma
    =
    \omega\left(\frac{\partial\gamma}{\partial\omega}\right)_{\rho,X},    \label{eq:dispersive_electrostriction_difference}
\end{equation}
which is an explicitly frequency-dependent quantity.
%It arises when the density variation of the Brillouin stored energy is identified with mechanical work. In contrast, the prescribed-field microscopic calculation yields the density derivative of the polarizability itself and leads to $\gamma_X$.
We emphasize that the comparison above concerns the hydrostatic, density-dependent contribution to the electrostrictive response considered in Ref.~\cite{Smith2015}, rather than a general description of optical stresses in elastic solids. In that work, the density derivative is applied to a solid composite metamaterial under hydrostatic compression, with the effective response depending on the compressibilities of its constituent materials. In the present treatment, we restrict the analysis to isotropic dielectric fluids, for which the density variation provides a direct description of the relevant bulk mechanical deformation. This restriction allows us to examine the underlying energy-exchange prescription independently of the additional strain-dependent optical couplings required for general solid media. Also, notice that the comparison so far does not, by itself, establishes that our dipole-based approach presented here or the phenomenological approach by Smith \textit{et al}. is universally applicable. Rather, it identifies the physical assumption that must be examined: whether the variation of the stored optical energy represents the mechanical work for the optical-source and thermodynamic constraints under consideration. A consistent resolution requires accounting for the work exchanged with the electromagnetic source, in addition to the energy stored in the optical and material degrees of freedom, which will be discussed in Section~\ref{sec:energy_exchange}.

%The result describes the volumetric optical coupling. In an elastic solid, the corresponding density variation is related to the trace of the strain tensor, $\delta\rho/\rho=-\nabla\cdot\mathbf u$. 
%Shear-induced changes in the dielectric response are not included in the present scalar model and require a separate photoelastic description. The independent-dipole relation in Eq.~\eqref{eq:isotropic_permittivity} is likewise an approximation; local-field corrections may be needed for dense materials.

\subsection{Dispersive radiation pressure at interfaces}
\label{ssec:radiation}

The bulk force in Eq.~\eqref{eq:isotropic_electrostriction} does not exhaust the optical stresses acting on a dielectric. At material interfaces, the discontinuity of the electromagnetic stress gives rise to a radiation pressure. For transmission from an isotropic dielectric medium 1 to medium 2, the cycle-averaged pressure is~\cite{Qiu2013,Ren2022}
\begin{equation}
    \langle P_{\mathrm{rad}}\rangle
    \!=\!
    -\frac{1}{4}
    \!\left[
        (\varepsilon_2\!-\!\varepsilon_1)|\mathbf E_{0\parallel}|^2
        \!-\!
        \left(\frac{1}{\varepsilon_2}\!-\!\frac{1}{\varepsilon_1}\right)
        |\mathbf D_{0\perp}|^2
    \right]\!,
    \label{eq:rad_press_geff}
\end{equation}
where $\varepsilon_i$ denotes the permittivity of medium $i$ at the optical frequency, $\mathbf E_{0\parallel}$ is the electric field component parallel to the interface, and $\mathbf D_{0\perp}$ is the electric displacement component perpendicular to it. This result, however, refers exclusively to material dispersion. For waveguide systems, Rakich \textit{et al}. have shown that an additional radiation pressure contribution due to waveguide (geometric) dispersion occurs, which scales linearly with the difference of group and phase indices~\cite{Rakich2011}.

These interface stress contributions are both distinct from the bulk density-dependent stress force, presenting, as far as we know, no conflicting theories for dispersive media.
%o media, whereas the bulk electrostrictive coupling depends explicitly on the density derivative of the permittivity. 
In general, they must be treated separately when evaluating the mechanical response of a heterogeneous dielectric regions.

% ============================================================
\section{Energy Exchange and Optical-Source Constraints}
\label{sec:energy_exchange}
% ============================================================

The preceding derivation identifies the bulk mechanical coupling through the density dependence of $\varepsilon_\mathrm r$. %To understand its relation to the dispersive Brillouin-energy prescription, 
We now examine the energy exchanged between the optical field, the internal oscillator, and the mechanical degrees of freedom. This distinction is particularly important in dispersive media, where, as we will see, the energy stored in the oscillator is generally not equal to the mechanical work associated with a change in density.

\subsection{Energy balance}
\label{sec:microscopic_energy_balance}

%The capacitor example above provides a useful reference for the dispersive case considered below. 
%In a dispersive medium, the stored energy includes contributions associated with the internal material degrees of freedom, and its appropriate expression is the Brillouin energy density. However, the variation of this stored energy alone does not determine the mechanical work: the energy exchanged with the optical source and the internal material degrees of freedom must also be accounted for. We therefore turn to an explicit microscopic energy balance for the Lorentz-oscillator model.

The instantaneous energy stored in the internal oscillator is
\begin{equation}
    H_{\mathrm{osc}}
    =
    \frac{m}{2}|\dot{\mathbf x}|^2
    +
    \frac{m}{2}\omega_0^2(Q)|\mathbf x|^2,
    \label{eq:oscillator_energy}
\end{equation}
where, for the following argumentation, we consider $\omega_0$ can depend on a generalized coordinate $Q$. The generalized force conjugate to $Q$ is then
\begin{equation}
    \mathcal F_Q
    =
    -\frac{\partial H_{\mathrm{osc}}}{\partial Q}
    =
    -\frac{m}{2}|\mathbf x|^2
    \left(\frac{\partial\omega_0^2}{\partial Q}\right)_X,
    \label{eq:microscopic_density_force}
\end{equation}
so that, with the oscillator solution from Eq.~\eqref{eq:oscillator_solution},
\begin{equation}
    \left\langle\mathcal F_Q\right\rangle
    =
    \frac{|\mathbf E_{0,\mathrm{loc}}|^2}{4}
    \left(\frac{\partial\alpha}{\partial Q}\right)_{\omega,X}.
    \label{eq:averaged_density_force}
\end{equation}

Taking the time derivative of the Hamiltonian, we obtain
\begin{align}
    \frac{dH_{\mathrm{osc}}}{dt}
    &=
    q\mathbf E_{\mathrm{loc}}\cdot\dot{\mathbf x}
    +
    \frac{m}{2}|\mathbf x|^2
    \left(\frac{\partial\omega_0^2}{\partial Q}\right)_X
    \dot Q,    
    \label{eq:three_term_energy_balance}
\end{align}
or, equivalently,
\begin{equation}
    \mathbf E_{\mathrm{loc}}\cdot\dot{\mathbf p}
    =
    \frac{dH_{\mathrm{osc}}}{dt}
    +
    \mathcal F_Q\dot Q.
    \label{eq:energy_exchange_partition}
\end{equation}
%The term in the left-hand side of the above equation is the power transferred from the field to the dipole. In the right-hand side, the first is the change in the stored oscillator energy, while the last term represents the mechanical power.
The left-hand side is the instantaneous power delivered from the local driving field to the oscillator. Therefore, this equation tells us that the energy transferred from the fields is partitioned between the change in internal oscillator energy and the mechanical work associated with the $Q$ variation.
%The left-hand side represents the power transferred from the local driving field to the oscillator. For an independently driven dipole, this energy exchange is supplied by the prescribed field source. In an interacting collection of dipoles, the complete energy balance must additionally account for energy exchanged through their mutual interactions.
For a monochromatic excitation, the cycle-averaged oscillator energy is
\begin{equation}
    \left\langle H_{\mathrm{osc}}\right\rangle
    =
    \frac{1}{4}
    \frac{\partial(\omega\alpha)}{\partial\omega}
    |\mathbf E_{0,\mathrm{loc}}|^2,
    \label{eq:averaged_stored_energy}
\end{equation}
whereas the cycle-averaged Lagrangian is
\begin{equation}
    \left\langle L_{\mathrm{osc}}\right\rangle
    =
    \frac{1}{4}\alpha|\mathbf E_{0,\mathrm{loc}}|^2.
    \label{eq:averaged_oscillator_lagrangian}
\end{equation}
% Their difference is
% \begin{equation}
%     \left\langle H_{\mathrm{osc}}\right\rangle
%     -
%     \left\langle L_{\mathrm{osc}}\right\rangle
%     =
%     \frac{\omega}{4}
%     \left(\frac{\partial\alpha}{\partial\omega}\right)_{\rho,X}
%     |\mathbf E_0|^2.
%     \label{eq:oscillator_energy_lagrangian_difference}
% \end{equation}

Consider a slow variation of $Q$ at fixed optical frequency and electric-field amplitude. The corresponding changes in stored oscillator energy and mechanical work are
\begin{align}
    \delta U_{\mathrm{osc}}
    &= \delta \langle H_{\mathrm{osc}} \rangle =
    \frac{|\mathbf E_{0,\mathrm{loc}}|^2}{4}
    \frac{\partial^2(\omega\alpha)}
    {\partial Q\,\partial\omega}
    \delta Q,
    \label{eq:stored_energy_density_variation}
    \\
    \delta W_{\mathrm{mech}}
    &= \delta \langle L_{\mathrm{osc}} \rangle=
    \frac{|\mathbf E_{0,\mathrm{loc}}|^2}{4}
    \left(\frac{\partial\alpha}{\partial Q}\right)_{\omega,X}
    \delta Q,
    \label{eq:mechanical_work_density}
\end{align}
where the last equation follows directly from $\delta \langle L_{\mathrm{osc}} \rangle  = \mathcal F_Q \delta Q$ and the principle of virtual work. The energy balance then gives
%Integrating the energy balance between adjacent steady states gives
\begin{equation}
    \delta W_{\mathrm{field}}
    =
    \delta U_{\mathrm{osc}}
    +
    \delta W_{\mathrm{mech}},
    \label{eq:field_work_partition}
\end{equation}
where $\delta W_{\mathrm{field}}$ is the work transferred from the optical field to the dipole during the change. The source maintaining the fixed field must account for this energy exchange.

In the non-dispersive limit, where the frequency dependence of the polarizability is negligible over the relevant optical bandwidth, we can see in Eqs.~\eqref{eq:stored_energy_density_variation} and \eqref{eq:mechanical_work_density} that $\delta U_{\mathrm{osc}}$ and $ \delta W_{\mathrm{mech}}$ become equal -- thus, in this case the stored energy variation can indeed be identified with mechanical work. This result provides a more detailed microscopic interpretation of the conventional non-dispersive electrostriction derivation found in Ref.~\cite{Boyd2020}, which was further discussed in Appendix~\ref{app:es}.

In a dispersive medium, however, the stored-energy variation and the mechanical work differ by
\begin{equation}
       \delta U_{\mathrm{osc}}-\delta W_{\mathrm{mech}}
    =
    \frac{\omega}{4}
    \frac{\partial^2\alpha}
    {\partial Q\,\partial\omega}
    |\mathbf E_{0,\mathrm{loc}}|^2\delta Q.
    \label{eq:dispersive_energy_difference}
\end{equation}
The additional frequency derivative therefore enters the variation of the stored oscillator energy, but not the generalized mechanical force obtained from the fixed-field microscopic Lagrangian. %In fact, this extra energy can be associated to the lagged response of the dipole, which is always trying to align its direction to the direction of the external field to minimize its energy. %The distinction follows from the energy partition in Eq.~\eqref{eq:energy_exchange_partition}, 

In the macroscopic regime, $\langle U_{\mathrm{osc}} \rangle$ becomes $u^{(E)}_\mathrm B$ (apart from a constant term), with the aid of Eq.~\eqref{eq:isotropic_permittivity} for the constitutive parameter $\varepsilon_\mathrm r$.  %effective substitution $\alpha\to\varepsilon_0 \varepsilon_\mathrm r$. 
If we further consider the generalized coordinate $Q$ to represent the mass density $\rho$, in analogy with Eq.~\eqref{eq:dispersive_energy_difference} we get
\begin{equation}
    \delta u^{(E)}_\mathrm B - \delta w_{\mathrm{mec}}= \frac{\varepsilon_0\omega}{4}
    \frac{\partial^2\varepsilon_\mathrm r}
    {\partial \rho\,\partial\omega}
    |\mathbf E_0|^2\delta \rho,
\end{equation}
where $w_{\mathrm{mec}}$ is the mechanical work per unit volume for the macroscopic process. This result clearly shows that the variation of the electric part of the Brillouin energy with density cannot be exclusively associated to mechanical work. Therefore, the phenomenological approach employed by Smith \textit{et al}. in Ref.~\cite{Smith2015} to study electrostriction in metamaterials, which results in the force density $\bb f_\mathrm B$ seen in Eq.~\eqref{eq:brillouin_force}, is in disagreement with the conservation of energy in a dispersive medium under fixed external fields. %One possible interpretation is that the variation of the internal oscillator degrees of freedom do not change the local mass density -- which requires variations in the center-of-mass coordinate --, and, consequently, cannot produce a force density in the deformable body.

Direct comparison between the two models can be performed by analyzing some measurements reported in the literature, as detailed in the next section.
\section{\label{sec:water}%
         Experimental distinction between dispersive electrostriction models in transparent liquids}
% ============================================================
To our knowledge, the spatio-temporal distribution of electrostriction has been studied only in Refs.~\cite{Astrath2022,Astrath2023}, for water samples, and in Ref.~\cite{Astrath2024}, for six transparent solvent samples. All three works employed the same all-optical experimental technique, with reported uncertainties smaller than 1\%. Although characterizing dispersive effects was not the main goal, Ref.~\cite{Astrath2024} in particular provides a good basis for experimental comparison of the two models discussed here, which will be presented in the following. Another interesting observable is the Brillouin gain, which can be measured in systems under stimulated Brillouin scattering (SBS) and scales quadratically with electrostrictive coupling~\cite{Boyd2020}. Its precise measurement in liquids, however, tend to be very difficult. Nevertheless, comparison of the two electrostriction models with the measurements of the Brillouin gain in water reported in Ref.~\cite{Erokhin1986} will also be carried out in the following.

\subsection{Photo-induced lens measurements in transparent liquids}

\begin{figure}[htp]
    \centering
    \includegraphics[width=1.0\linewidth]{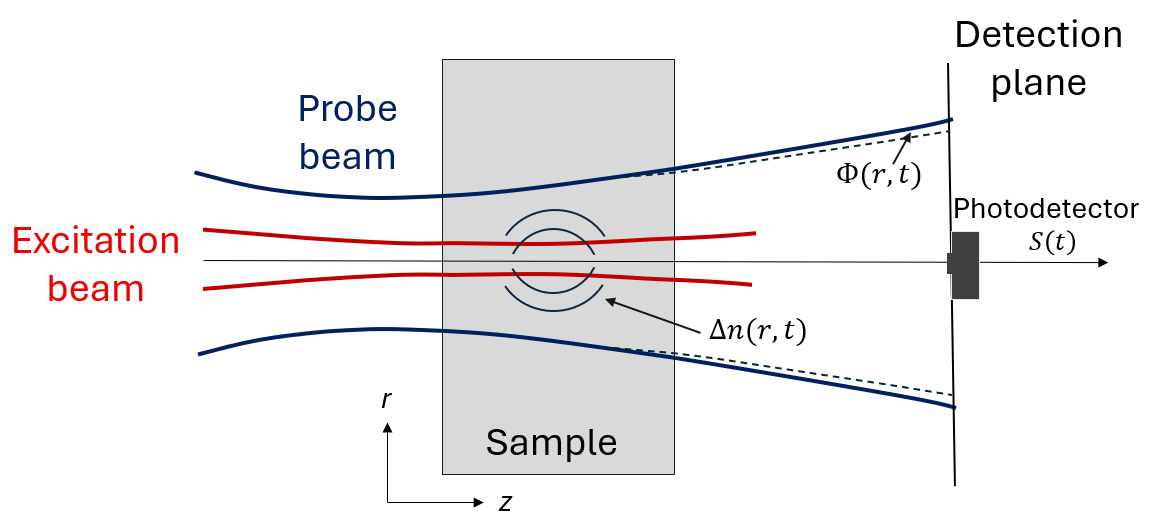}
    \caption{Photo-induced lensing technique scheme. The pump beam causes a modulation in the local refractive index, which is then monitored through the probe beam's transient intensity variation measured at the photodetector.}
    \label{fig:PIL}
\end{figure}

An earlier work of some of the authors  presented measurements of the so-called photo-induced lens signal in six different transparent liquids~\cite{Astrath2024}. These measurements can be used to discriminate between the two competing models presented in the last sections for dispersive electrostriction. In the all-optical pump-probe technique employed in Ref.~\cite{Astrath2024}, a high irradiance, nanosecond pulsed beam (pump beam) excites the sample, generating an increase in local pressure due to electrostriction, as well as some small local heat deposition (see Figure~\ref{fig:PIL}). The medium then relaxes through the emission of acoustic waves, which modulate the local index of refraction. A second, low-irradiance beam with a different wavelength (probe beam) traverses the sample, having its phase dynamically varied by the refractive index modulation. The experimental signal of the technique is then the time-dependent intensity of the probe beam, which is monitored by a photodetector in the far-field region. This measurement offers information on the transient relaxation dynamics of the sample, which allows for comparison of different electrostriction models.%~\cite{Astrath2022}. 

For a gaussian excitation beam a cylindrical coordinate system can be conveniently adopted, and the governing equations of the acoustic pressure field $p(r,t)$ and temperature field $T(r,t)$ within the pump and probe interaction region are~\cite{Astrath2022} 
\begin{equation}\label{eq:pT}
    \nabla^2p-\frac{1}{v_\mathrm a^2}\frac{\partial^2 p}{\partial t^2}=\nabla\cdot \bb f-\frac{\beta A_e}{c_p}\frac{\partial I}{\partial t}
\end{equation}
and
\begin{equation}
    \rho c_p\frac{\partial T}{\partial t}-k\nabla^2 T= A_e I,
\end{equation}
where $v_\mathrm a$ is the acoustic velocity, $\beta$ is the volumetric thermal expansion coefficient, $A_e$ is the optical absorption coefficient at the pump beam wavelength, $c_p$ is the specific heat at constant pressure, $I(r,t)$ is the pump beam intensity and $k$ the thermal conductivity. In Eq.~\eqref{eq:pT}, the source term that depends on $\nabla\cdot\bb f$ is associated to the electrostriction-launched acoustic waves, while the term depending on $\partial_t I$ describes the thermal expansion acoustic waves.

The phase variation in the probe beam, on its turn, is given as $\Phi(r,t) = 2\pi L \Delta n(r,t)/\lambda_\mathrm p$, where $L$ is the thickness of the sample, $\lambda_\mathrm p$ the probe beam wavelength and $\Delta n(r,t)$ the index modulation, given as
\begin{equation}
    \Delta n(r,t) = n_{2,\mathrm{eff}} I(r,t)+\frac{\partial n}{\partial p} p(r,t)+\frac{\partial n}{\partial T}T(r,t).
\end{equation}
In the above equation, $n_{2,\mathrm{eff}}$ denotes the effective optical Kerr coefficient, $\partial n /\partial p$ the piezo-optic coefficient and $\partial n/\partial T$ the thermo-optic coefficient. These three coefficients must be given at the probe beam wavelength.

At last, the experimental signal $S(t)$ measured at the center of the photodetector is~\cite{Shen1992}
\begin{equation}
    S(t) = \left|\int_0^{\infty}\frac{2r}{w_\mathrm p^2}\exp\left[-(1+iV)\frac{r^2}{w_\mathrm p^2}-i\Phi(r,t)\right] \dd r\right|^2,
\end{equation}
with $w_\mathrm p$ being the probe beam waist at the sample and $V$ an experimental parameter related to the geometry of the setup.

%In particular, we will consider here from Ref.~\cite{Astrath2023} the measurements for chloroform and dichloromethan (DCM) samples, which present, at the pump beam wavelength (532~nm), a good balance between dispersion and low-absorption. 
We will consider here the measurements of all six low-loss liquids reported in Ref.~\cite{Astrath2024}: ethanol, chloroform, ethylene glycol, dimethylformamide (DMF), dichloromethane (DCM), and tetrahydrofuran (THF). In the transient signals analyzed 
$\varepsilon_\mathrm r$ remains being directly proportional $\rho$, as in its definition through Eq.~\eqref{eq:isotropic_permittivity}, due to the impulsive excitation. Discussion on this consideration is presented in Section~\ref{sec:discussion}.
Thus, in this regime we have $\gamma = n^2-1$, while $\gamma_\mathrm B = \rho\partial_{\rho}\partial_{\omega}(\omega\varepsilon_\mathrm r) = \gamma+2n(n_\mathrm g-n)$, where $n$ is the phase index and $n_\mathrm g$ is the group index. Table~\ref{tab:rmsd} shows the values of the refractive indices and the ratio $\gamma_\mathrm B/\gamma$ of all six liquids according to Sellmeier model fits from the literature. Notice that due to the linearity of the acoustic wave equation, the electrostriction-launched acoustic waves must then be between 6-10\% larger in amplitude for the different samples in the $\gamma_\mathrm B$-model. The remaining relevant experimental parameters can be found in the main text and Supplementary Information of Ref.~\cite{Astrath2024}. 

\begin{table}[htb]
    \centering
     \caption{Refractive indices of the samples, as well as electrostrictive parameters and root-mean-square deviations for the two models considered. Wavelength is taken as 532~nm and temperature approximately as 20~$^{\circ}$C.}
    \begin{tabular}{lcccc} 
    \hline    
    \hline
        Sample & $n$ & $n_\mathrm g$ & $\gamma_\mathrm B/\gamma$  & $\sigma_{\gamma_\mathrm B}/\sigma_{\gamma}$ \\
        \midrule
        Ethanol~\cite{Chang2024} &1.36  &1.39  &1.07  & 1.80\\
        Chloroform~\cite{Chang2024}& 1.45 &1.48  & 1.10 & 0.85\\
        Ethylene glycol~\cite{Jakubczyk2023,Jakubczyk2024Correction} &1.43  &1.46  &1.07  & 1.61\\
        DCM~\cite{Chang2024}&1.42 &1.46  &1.08  & 1.14\\
        DMF~\cite{Campo2009} &1.43  &1.47  & 1.10 & 1.42\\
        THF~\cite{Chang2024} &1.41  &1.43  &1.06  & 1.12\\
        \hline
        \hline
    \end{tabular}
    \label{tab:rmsd}
\end{table}
%Based on the Sellmeier model for refractive index presented in Ref.~\cite{Chang2024}, for chloroform we have $n=1.45$ and $n_\mathrm g=1.48$, while for DCM we have $n=1.42$ and $n_\mathrm g=1.46$. These values generate the ratio $\gamma_B/\gamma\approx 1.09$ and $\gamma_B/\gamma\approx 1.08$, respectively. Therefore, due to the linearity of the acoustic wave equation, the electrostriction-launched acoustic waves must be approximately 8-9\% larger in amplitude for the $\gamma_\mathrm B$-model. The remaining experimental parameters can be found in the main text and Supplementary Information of Ref.~\cite{Astrath2024} . 

%\textcolor{red}{Figure 2 shows the calculated contribution of each relaxation mode to the experimental signal, along with the experimental data from Ref.~\cite{Astrath2024}. The $\gamma$-model shows better agreement for both samples considered.  Thermal expansion and electronic Kerr nonlinearities are also seen, but they can be easily distinguished from the electrostrictive response due to their different temporal behavior, while also presenting small relative contribution. Therefore, as the reported experimental uncertainties of the method are smaller than 1\%, the comparison favors the microscopic model of this work. Additional numerical calculations with the remaining four liquids probed in Ref.~\cite{Astrath2024} led to the same conclusions, but are not shown here.}% -- however, due to a higher contribution of thermal expansion, 

The comparison to the experiment is performed through the calculation of the root-mean-square deviation, $\sigma$, between the measured values of $S(t)$ and the signal predicted with each electrostriction model, for each sample (see Appendix~\ref{app:rmsd}). We can see in the last column of Table~\ref{tab:rmsd} the ratio of the $\sigma$ value obtained with the $\gamma_\mathrm B$-model, denoted by $\sigma_{\gamma_\mathrm B}$, to the $\sigma$ value obtained with the $\gamma$-model, denoted by $\sigma_{\gamma}$. For all six samples, except chloroform, the $\gamma$-model presents smaller deviations when compared to the $\gamma_\mathrm B$-model. If we further normalize each sample's data by its peak-to-peak value and calculate the global normalized root-mean-square deviation with equal weights for each sample, we obtain a global $\sigma_{\gamma_\mathrm B}/\sigma_{\gamma}$ ratio of approximately 1.34. This statistical treatment shows that the $\gamma$-model for electrostriction reproduces the data from Ref.~\cite{Astrath2024} better than the $\gamma_\mathrm B$-model.

%It is important to notice here that the experimental signals $S(t)$ from Ref.~\cite{Astrath2024} had two fitting parameters: $A_e$ and the effective optical Kerr coefficient, $n_{2,\mathrm{eff}}$. Both fitted values were in accordance with experimental works from the literature. Also, both $A_e$ and $n_{2,\mathrm{eff}}$ are parameters that do not affect the behavior of the electrostriction-launched waves, being respectively relevant only for thermal expansion and heat transfer, and for the optical Kerr effect. Moreover, the Kerr effect is essentially an electronic response, which occurs before the acoustic waves are launched, while the thermal expansion wave is out of phase with the electrostriction-launched wave~\cite{Tam1986}, meaning that, the former is near zero when the latter is at is peak. Thus, we expect that the presence of these two fitted parameters do no affect significantly the conclusion drawn in the last paragraph from the statistical analysis, which favors the $\gamma$-model for electrostrictive coupling.  

It is important to notice that the experimental signals $S(t)$ reported in Ref. [21] were modeled using two adjustable parameters: the optical absorption coefficient $A_e$ and the effective nonlinear refractive index $n_{2,\mathrm{eff}}$. Both fitted values were reported to be consistent with independently available experimental data. Within the adopted model, these parameters affect contributions that are distinct from the electrostriction-generated acoustic waves: $A_e$ determines the thermal expansion waves and the persistent thermal-deposition signal, whereas $n_{2,\mathrm{eff}}$ governs the optical Kerr contribution. In particular, the Kerr signal is confined to the excitation-pulse duration, while the thermoelastic and electrostriction-generated acoustic contributions oscillate out of phase, such that the former becomes small near the extrema of the latter~\cite{Heritier1983,Tam1986}. Consequently, these additional contributions are temporally and physically decoupled, to a good approximation, from the electrostrictive response being compared. This separation reduces the sensitivity of the model comparison to the two fitted parameters and supports the robustness of the preference for the $\gamma$-model observed in the statistical analysis from the last paragraph.

%, yielding a global normalized RMSD approximately 25\% smaller than that of the $\gamma_B$-model. 
% \begin{eqnarray}
%   \sigma(\gamma_e)= \left[\frac{1}{N_e}\sum_{k=1}^{k=N_e} S^2_{\mathrm {exp}}(t_k)-S^2_{\mathrm{theo}}(t_k,\gamma_e)\right]^{1/2},  
% \end{eqnarray}
% where $N_e$ is the number of measurements for each fluid, $t_k$ is the discrete time

\subsection{Brillouin gain measurement in water}\label{sec:gb}

Experimental investigations covering multiwavelength measurements should provide valuable additional information on the dispersive electrostriction behavior. In this context, one convenient observable is the Brillouin gain stemming from stimulated Brillouin scattering processes, which scales quadratically with the electrostrictive coupling~\cite{Boyd2020} -- as opposed to the linear coupling of the acoustic pressure just discussed. 

Systematic measurements of Brillouin gain for dielectric liquids across low-loss bandwidths are however unknown to us. One recognized experimental difficulty in this context lies in the precise determination of the acoustic damping, whose uncertainties tend to be dominant~\cite{Bouvet2025}. Theoretically, one excellent sample possibility to probe SBS is water, which is a low-loss dielectric in the visible and near-visible ranges, with refractive index empirically known, to good precision, as function of mass density, temperature and wavelength~\cite{Harvey1998}. In this context, comparison of the theoretical result for the two electrostriction models can be carried out with Ref.~\cite{Erokhin1986}, where the SBS gain, hypersound decay time and sound velocity at $1060$~nm excitation were all determined in the same experiment. 

More specifically, in the backward scattering geometry the Brillouin gain $g_\mathrm B$ is given as~\cite{Boyd2020}
\begin{equation}
    g_{\mathrm{B}}=\frac{\gamma^2_e}{4 n^3 c \rho_0 v_{\mathrm{a}}\Gamma'},
\end{equation}
where $\Gamma'$ is the acoustic damping parameter, $c$ is the speed of light in vacuum and $\rho_0$ is the unperturbed mass density. In the above equation, $\gamma_e$ can be either $\gamma$ or $\gamma_\mathrm B$. With the aid of the formulation of Ref.~\cite{Harvey1998} for the water refractive index (see Appendix~\ref{app:IAPWS}), we obtained $\gamma=0.834$ and $\gamma_\mathrm B=0.896$ at temperature 20~$^{\circ}$C and wavelength 1060~nm, which lead to theoretical values for $g_\mathrm B$, respectively, of 4.0~cm/GW and 4.6~cm/GW. The additional parameters employed in the calculation were~\cite{Haynes2017} $\rho_0=998$~kg/m$^3$, $v_{\mathrm{a}}=1482$~m/s and $\Gamma'=4.2$~mm$^2$/s. Specifically, $\Gamma'$ was calculated as~\cite{Kinsler2000} $\Gamma'=(4 \eta_s/3 + \eta_b)/\rho_0$, where $\eta_s$ and $\eta_b$ are the shear and bulk viscosity, respectively, with values adopted as~\cite{Huber2009} $\eta_s = 1.0$~mPa$\cdot$s and~\cite{Holmes2011} $\eta_b = 2.86 \eta_s$.
The measured value of $g_\mathrm B$ from Ref.~\cite{Erokhin1986} at 20~$^{\circ}$C and 1060~nm is 3.8~cm/GW, with 20\% absolute error -- a result which, again, favors the $\gamma$-model.

Notice that the formulation of Ref.~\cite{Harvey1998} used in the above calculations does consider the variation of the squared refractive index with density in water through a nonlinear empirical relation detailed in %the use of the Lorentz-Lorenz function~\cite{Kragh2018} (see 
Appendix~\ref{app:IAPWS}. %This is the correct description in this case since, for continuous wave excitation as taken in Ref.~\cite{Erokhin1986} for the measured $g_\mathrm B$ comparison, the material can indeed reach a new equilibrium density distribution. 
Further discussion will be provided in the next section. 

\section{Discussion}
\label{sec:discussion}

Within the scalar, spatially local constitutive model considered here, the bulk force density acting on a deformable homogeneous medium is given by Eq.~\eqref{eq:continuum_force_general}. However, it is important to clarify how $\varepsilon_\mathrm r$ varies with $\rho$ under different experimental conditions. For dilute media, it is usually sufficient to consider the dipoles as independent, which leads to the linear relation between $\varepsilon_\mathrm r$ and $\rho$ stemming intrinsically from the homogenization procedure. This can be seen in Eq.~\eqref{eq:isotropic_permittivity}, as $Nm=\rho$, where $m$ denotes the dipole mass. In condensed matter, dipole-dipole interactions cannot, in general, be neglected. One common approach to incorporate such interactions in the material response is to employ the Clausius-Mossotti equation, which relates permittivity and mass density, in equilibrium, as~\cite{Jackson1999}
\begin{equation}\label{eq:CM}
    \frac{\varepsilon_\mathrm r-1}{\varepsilon_\mathrm r+2}=\frac{\alpha\rho}{3m\varepsilon_0}.
\end{equation}
Under optical excitation, this equation is usually generalized to be implicitly frequency-dependent by the substitution $\varepsilon_\mathrm r= n^2$, which leads to the so-called Lorentz-Lorenz (L-L) equation~\cite{Kragh2018}.
Specifically, measurements of the electrostriction-launched acoustic waves under nanosecond pulsed excitation in transparent liquids were reported in Refs.~\cite{Astrath2022,Astrath2023,Astrath2024} with the photo-induced lens technique. In all of them, good agreement was found by using the force density $\bb f$ seen in Eq.~\eqref{eq:ff}. As noted earlier, this form follows whenever $\varepsilon_\mathrm r=n^2$ is linear in $\rho$. For these experiments, the observed acoustic waves were generated by excitations too fast (less than 10~ns) for significant local density variations to take place. Therefore, within this impulsive excitation regime, such waves can be described as generated by electrostrictive effects with the unperturbed refractive index -- which, in our description, follows from Eq.~\eqref{eq:isotropic_permittivity}. 
As a result, $(n^2-1)$ is then proportional to $\rho$ and the force density seen in Eq.~\eqref{eq:ff} directly follows.   
In contrast, in situations where the acoustic fields are such that the driven acoustic density modulation approaches a steady-state amplitude, the L-L relation can be applied and yields $\gamma=\rho(\partial n^2/\partial \rho)_T=(n^2-1)(n^2+2)/3$. This result leads to a factor $\gamma$ larger then the impulsive case just discussed, occurring due to the increase in local $n^2$ stemming from the electrostrictive compression -- which, in turn, enhances electrostriction itself. Indeed, electrostriction is interpreted as a nonlinear effect in this situation~\cite{Boyd2020}. This is the case for the Brillouin gain measurement reported in Ref.~\cite{Erokhin1986}. Although a Q-switched laser is employed, the excitation conditions differ significantly from the impulsive photoacoustic measurements discussed above. The two reference waves and the Stokes signal generate a coherent electrostrictive drive at the acoustic beat frequency, which is maintained throughout the approximately 40~ns optical pulse. For water, the measured acoustic amplitude lifetime was approximately 1.87~ns, so that the pulse duration exceeds it by more than an order of magnitude. The experiment therefore probes a resonantly driven density modulation whose amplitude approaches a stationary value near the pulse maximum, rather than a freely evolving acoustic wave launched by an isolated impulsive force. The corresponding change in optical permittivity is governed by its density derivative. Since molecular structural relaxation in water occurs on picosecond timescales~\cite{Buchner1999}, substantially shorter than the acoustic period, an equilibrium refractive index formulation provides a reasonable constitutive description of this response. We therefore calculate the electrostrictive coefficient using the full density-dependent formulation from Ref.~\cite{Harvey1998}. This empirical model was precisely developed for water, so it is expected to provide better results than the L-L relation. In the calculation of $\gamma$ and $\gamma_\mathrm B$, $T$ was held constant in obtaining the partial density-derivative. For hypersonic components of the excitation, the correct thermodynamical variable to be held constant is entropy~\cite{Boyd2020}. The difference in the derivatives is
\begin{equation}
    \left(\frac{\partial \varepsilon_\mathrm r}{\partial \rho}\right)_S=\left(\frac{\partial \varepsilon_\mathrm r}{\partial \rho}\right)_T+\left(\frac{\partial \varepsilon_\mathrm r}{\partial T}\right)_{\rho}\left(\frac{\partial T}{\partial \rho}\right)_S.
\end{equation}
The last term in the above equation can be shown to be proportional to $(c_p-c_V)$ (where $c_V$ is the specific heat at constant volume)~\cite{Callen1985}. Such term is negligible for water when compared to the isothermal derivative, as $(c_p/c_v-1)$ is only of order $10^{-3}$~\cite{ElHawary2023}. %, with the thermodynamic derivative taken at constant entropy for the propagating acoustic mode.
%In particular, as stated earlier, the value of $g_\mathrm B$ calculated in Section~\ref{sec:gb} with the empirical formulation detailed in Appendix~\ref{app:IAPWS} do contain a term of this form. In fact, it also contains a typically small term proportional to $\rho^2$, which is not of the L-L form. One possible explanation for this more complex behavior is that the L-L result, which is an extension of the Clausius-Mossoti relation seen in Eq.~\eqref{eq:CM}, was derived for non-polar media, while water is a polar medium. 
At last, we notice that additional experiments that employ static fields also present the $\gamma$ factor as stemming from the the Clausius-Mossoti relation~\cite{Hakim1962,Zimmerli1999}, in accordance with the above analysis. %At last, notice that we considered $T$ to be held constant in calculating the partial density-derivative that defines $\gamma$ and $\gamma$. For hypersonic components of the excitation, the correct thermodynamical variable to be held constant is entropy~\cite{Boyd2020}. The difference in the derivatives is
% \begin{equation}
%     \left(\frac{\partial \varepsilon_\mathrm r}{\partial \rho}\right)_S=\left(\frac{\partial \varepsilon_\mathrm r}{\partial \rho}\right)_T+\left(\frac{\partial \varepsilon_\mathrm r}{\partial T}\right)_{\rho}\left(\frac{\partial T}{\partial \rho}\right)_S.
% \end{equation}
% The last term in the above equation can be shown to be proportional to $(c_p-c_V)$ (where $c_V$ is the specific heat at constant volume)~\cite{Callen1985}.%, which is a quantity typically very small for condensed matter samples at room temperature and far from phase transitions. 

An instructive example in which the Brillouin energy directly determines the mechanical work is an isolated optical cavity undergoing an adiabatic deformation. In this case, the mode occupation $N_\mathrm p$ of a lossless cavity remains constant, and its total energy is $U_B=N_\mathrm p\hbar\omega_c$, where $\hbar$ is the reduced Planck constant and $\omega_c$ is the deformation-dependent resonance frequency. The generalized mechanical force therefore follows from the variation of the total mode energy, $\mathcal F_Q=-(\partial U_B/\partial Q)_{N_\mathrm p}$, so that $\delta W_{\mathrm{mech}}=-\delta U_B$. Importantly, however, this global energy balance does not imply that the local mechanical force is obtained by differentiating the Brillouin energy density with respect to the material density at fixed electric-field amplitude. During an adiabatic cavity deformation, the field amplitude changes as the mode is renormalized to maintain its fixed occupation. For example, as shown in Appendix~\ref{app:cavity}, in a homogeneous dispersive Fabry–Pérot cavity of fixed length, the resonance condition gives $\partial_Q\omega_c=-(\omega_c/n_g)(\partial_Q n)_\omega$. %, where $n$ and $n_g$ are the phase and group indices, respectively. 
Using the Brillouin energy to normalize the mode, the resulting material force is proportional to $(\partial_Q\varepsilon_r)_\omega$, rather than to its frequency derivative. Thus, the cavity provides a clear example in which the variation of the total Brillouin energy gives the mechanical work directly, while also illustrating that the resulting local force depends on the optical constraint and cannot, in general, be inferred from a density derivative of the Brillouin energy evaluated at fixed field amplitude.

%The present analysis identifies the density dependence of the microscopic polarizability as the origin of the bulk electrostrictive coupling in the fixed-field model. It also clarifies why differentiating the Brillouin stored energy leads to a different dispersive contribution in typical fixed-source light-matter systems. Rather than treating these expressions as interchangeable force laws, their applicability should be assessed according to the physical constraints governing the optical source and the material response. For example, the Brillouin energy can indeed be directly associated to work on an optical cavity undergoing mechanical deformation under fixed photon number.

An important limitation of the present analysis is its restriction to spatially local constitutive response. %Our conclusion concerning temporal dispersion should therefore be understood within the prescribed-field mechanical variation considered here: although temporal dispersion modifies the constitutive coefficients, the frequency-derivative contribution to the Brillouin energy does not appear as an additional mechanical force in this formulation. 
Spatial dispersion introduces a distinct issue, since a deformation modifies not only the local material response but also its nonlocal spatial kernel. For a narrowband field, this dependence is associated with wavevector derivatives of the constitutive tensors and with the generalized group velocity $\mathbf v_g=\nabla_{\mathbf k}\omega$, where $\bb k$ is the wavevector. Energy–momentum formulations for spatially dispersive media and effective-medium treatments of metamaterial electrostriction have already demonstrated the relevance of such terms~\cite{ToptyginLevina2016,Yaghjian2018,Sun2015}. Likewise, optical forces on chiral molecules and particles have been extensively investigated~\cite{Golat2024,Genet2022,Morro1997}. However, connecting these results to the bulk mechanical stress and deformation of a continuous spatially dispersive chiral medium requires an explicit treatment of the %strain dependence of its 
nonlocal constitutive response. This constitutes a natural extension of the present work.

At last, we notice that although the density-dependent formulation considered here also describes the hydrostatic component of optical stresses in solids, a general extension to elastic media requires accounting for the tensorial photoelastic response~\cite{Nelson1971} and the associated elastic constitutive relations. The conclusions concerning the absence of an additional temporal-dispersion term should therefore be understood within the scalar, spatially local density-dependent model considered here.

% ============================================================
\section{\label{sec:conclusions}Conclusions}
% =========================================

We have investigated optical forces in temporally dispersive dielectrics using a microscopic model of driven electric dipoles. By deriving the mechanical response from the on-shell Lagrangian and applying the principle of virtual work, we obtained a bulk electrostrictive force whose coupling coefficient is governed by the density derivative of the dielectric permittivity, which coincides with the conventional form for non-dispersive materials as well. Therefore, no extra, explicitly frequency-dependent term was found for electrostriction in dispersive media.% The conventional density-dependent result therefore follows directly from the fixed-field microscopic model.

A central outcome of this work is the distinction between this microscopic mechanical coupling and the alternative prescription obtained from the density variation of the Brillouin stored energy. The latter introduces an additional contribution proportional to the frequency derivative of the conventional electrostrictive coefficient, as proposed by Smith \textit{et al}.~\cite{Smith2015}. By examining the energy balance of the driven oscillator, we showed that the electromagnetic field supplies energy that is partitioned between the change in stored oscillator energy and the mechanical work associated with the density variation. These two contributions are generally different in dispersive media, so that the identification of electrostriction with the density-derivative of the Brillouin energy is not theoretically justified. This conclusion holds even for the case of adiabatic deformation of an optical cavity with fixed mode occupation -- a situation where the Brillouin energy does equal the available work, but the generalized force nevertheless contains no additional frequency-dependent terms.
%Consequently, the additional frequency derivative appears when the variation of the stored Brillouin energy is identified with mechanical work, but does not arise from the prescribed-field mechanical variation of the microscopic oscillator Lagrangian.

Comparison of the two electrostriction models with experimental results from literature were also carried out. First, photo-induced lens measurements for six different transparent liquids were considered~\cite{Astrath2024}. Although the difference in force density predicted by the models was less than 10\%, the global root-mean-square deviation was found to be smaller for the $\gamma$-model, with the $\gamma_\mathrm B$-model exceeding it by approximately 34\%. %while also presenting a better reduced-$\chi^2$ measure. 
Additionally, a measurement of Brillouin gain in water also presented better agreement with the conventional electrostriction theory~\cite{Erokhin1986}.

The theoretical argumentation provided along with the experimental comparisons strongly suggest that electrostriction in transparent fluids depends only on the phase refractive index, with no additional contributions of the group refractive index, contrary to the theoretical results from Smith \textit{et al}.~\cite{Smith2015}.
\begin{acknowledgments}
N.G.C.A. and B.A. acknowledge support from CNPq (grant agreement 304738/2019-0 and 305333/2023-2), CAPES (Finance Code 001), Fundação Araucária and FINEP. M.L. is a Research Associate of the Fonds de la Recherche Scientifique – FNRS. This research was funded in whole or in part by the Austrian Science Fund (FWF) 10.55776/PAT4107326.
\end{acknowledgments}

%===============================
\section*{Data availability statement}
All data that support the findings of this work can be obtained upon reasonable request.
%===============================

%===============================
\section*{Conflict of interest}
The authors declare the following financial interests/personal relationships which may be considered as potential competing interests: N.G.C. Astrath reports financial support was provided by State University of Maringá.
%===============================

%===============================
% \section*{Author contributions}
% B. Anghinoni: Conceptualization, Methodology, Formal analysis, Investigation, Visualization, Writing – original draft, Writing – review \& editing. M. Partanen: Formal analysis, Writing – review \& editing. M. Lobet: Formal analysis, Writing – review \& editing.
% V. Stummer: Formal analysis, Writing – review \& editing.
% A. Baltuška: Formal analysis, Writing – review \& editing.
% B. Lendl: Formal analysis, Writing – review \& editing.
% N. G. C. Astrath: Conceptualization, Formal analysis, Supervision, Project administration, Funding acquisition, Writing – review \& editing.
%===============================

% ============================================================
\appendix

\section{Electrostriction force in a capacitor}\label{app:es}

We briefly review the classical derivation of electrostriction using a parallel-plate capacitor filled with a homogeneous dielectric liquid, following the energy argument discussed in Ref.~\cite{Boyd2020}. This simple system provides a useful illustration of the role played by the external electrical source in the conversion of electromagnetic energy into mechanical work.

Consider a capacitor of plate area $A$ and separation $d$, completely filled with a dielectric characterized by a real relative permittivity $\varepsilon_r(\rho)$. Its capacitance is
\begin{equation}
C(\rho)=\varepsilon_0\varepsilon_r(\rho)\frac{A}{d}.
\label{eq:capacitance}
\end{equation}

We first consider the voltage-controlled configuration, in which an external source maintains a constant voltage $V$ across the plates. A small density variation $\delta\rho$ changes the capacitance by
\begin{equation}
\delta C=
\varepsilon_0\frac{A}{d}
\left(\frac{\partial\varepsilon_r}{\partial\rho}\right)_T
\delta\rho.
\label{eq:capacitance_variation}
\end{equation}

The corresponding change in the charge stored on the capacitor is $\delta Q=V\delta C$. Consequently, the work supplied by the voltage source is
\begin{equation}
\delta W_{\mathrm{s}}=V\delta Q=V^2\delta C.
\label{eq:source_work_cap}
\end{equation}

The electrostatic energy stored in the capacitor is $U_{\mathrm{em}}=CV^2/2$, and therefore
\begin{equation}
\delta U_{\mathrm{em}}=\frac{1}{2}V^2\delta C.
\label{eq:field_energy_cap}
\end{equation}

Energy conservation requires the work supplied by the source to account for both the change in stored electromagnetic energy and the mechanical work delivered to the dielectric. Thus,
\begin{equation}
\delta W_{\mathrm{s}}
=
\delta U_{\mathrm{em}}+\delta W_{\mathrm{mech}},
\label{eq:cap_energy_balance}
\end{equation}
which gives
\begin{equation}
\delta W_{\mathrm{mech}}
=
\frac{1}{2}V^2\delta C.
\label{eq:cap_mechanical_work}
\end{equation}

The source therefore supplies twice the mechanical work: one half increases the stored electromagnetic energy, while the other half is transferred to the material. Dividing Eq.~\eqref{eq:cap_mechanical_work} by the capacitor volume $Ad$, and using the parallel-capacitor field $E=V/d$, we obtain the mechanical work density
\begin{equation}
\delta w_{\mathrm{mech}}
=
\frac{1}{2}\varepsilon_0 E^2
\left(\frac{\partial\varepsilon_r}{\partial\rho}\right)_T
\delta\rho.
\label{eq:cap_work_density}
\end{equation}

To identify the associated electrostrictive pressure, we consider the work required to compress a material element. Following the usual convention for the electrostrictive pressure contribution $p_{\mathrm{st}}$, this work density is
\begin{equation}
\delta w_{\mathrm{mech}}
=
p_{\mathrm{st}}\frac{\delta V}{V}
=
-p_{\mathrm{st}}\frac{\delta\rho}{\rho},
\label{eq:cap_compression_work}
\end{equation}
where mass conservation has been used in the second equality. Equating Eqs. \eqref{eq:cap_work_density} and \eqref{eq:cap_compression_work}, we obtain
\begin{equation}
p_{\mathrm{st}}
=
-\frac{\varepsilon_0}{2}\rho
\left(\frac{\partial\varepsilon_r}{\partial\rho}\right)_T E^2
=
-\frac{\varepsilon_0}{2}\gamma E^2,
\label{eq:classical_electrostrictive_pressure}
\end{equation}
where
\begin{equation}
\gamma=
\rho\left(\frac{\partial\varepsilon_r}{\partial\rho}\right)_T
\label{eq:classical_gamma}
\end{equation}
is the conventional electrostrictive coefficient. %Its negative pressure contribution draws the dielectric toward regions of higher electric-field intensity, increasing the local density.

The same result is obtained for an isolated capacitor at fixed charge. In that case, the source is disconnected and the stored energy is $U_{\mathrm{em}}=Q^2/(2C)$. Since
\begin{equation}
\delta U_{\mathrm{em}}
=
-\frac{1}{2}V^2\delta C,
\end{equation}
energy conservation gives $\delta W_{\mathrm{mech}}=-\delta U_{\mathrm{em}}=V^2\delta C/2$, recovering Eq.~\eqref{eq:cap_mechanical_work}. The two electrical constraints therefore lead, in this non-dispersive example, to the same electrostrictive pressure when expressed in terms of the actual electric field, although the energy exchange with the source is different.

\section{Quantitative comparison of the photo-induced-lens signals}\label{app:rmsd}

To quantitatively compare the agreement between the two electrostriction models and the experimental photo-induced-lens measurements from Ref.~\cite{Astrath2024}, we calculate the root-mean-square deviation (RMSD) between the measured and theoretically predicted detector signals. Let $S_j^{\mathrm{exp}}(t_k)$ denote the measured signal for sample $j$ at time $t_k$, and $S_{j,M}(t_k)$ the corresponding theoretical prediction, where $M\in\{\gamma,\gamma_\mathrm B\}$ identifies the electrostriction model.

For each sample, the experimental peak-to-peak signal amplitude is defined as
\begin{equation}
A_{j,\mathrm{pp}}
=
\max_k S_j^{\mathrm{exp}}(t_k)
-
\min_k S_j^{\mathrm{exp}}(t_k).
\label{eq:pil_peak_to_peak}
\end{equation}

The normalized RMSD for sample $j$ and model $M$ is then calculated as
\begin{equation}
\sigma_{j,M}
=
\frac{1}{A_{j,\mathrm{pp}}}
\sqrt{
\frac{1}{N_j}
\sum_{k=1}^{N_j}
\left[
S_{j,M}(t_k)-S_j^{\mathrm{exp}}(t_k)
\right]^2
},
\label{eq:pil_normalized_rmsd}
\end{equation}
where $N_j$ is the number of experimental data points considered for that sample. The theoretical signals are evaluated at the corresponding experimental sampling times. The normalization by the experimental peak-to-peak amplitude makes the deviations dimensionless and allows comparison between samples with different signal amplitudes.

To compare the two electrostriction prescriptions for each liquid, we introduce the ratio
\begin{equation}
R_j=
\frac{\sigma_{j,\gamma_{\mathrm B}}}
{\sigma_{j,\gamma}}.
\label{eq:pil_rmsd_ratio}
\end{equation}
Values $R_j>1$ indicate a smaller deviation for the conventional $\gamma$-model, whereas $R_j<1$ indicate better agreement with the $\gamma_\mathrm B$-model.

For an overall comparison across the six liquids, an equally weighted global normalized RMSD is defined as
\begin{equation}
\sigma_M^{\mathrm{global}}
=
\sqrt{
\frac{1}{N_s}
\sum_{j=1}^{N_s}
\sigma_{j,M}^{\,2}
},
\label{eq:pil_global_rmsd}
\end{equation}
where $N_s=6$ is the number of samples. This definition assigns equal weight to each liquid, independently of its absolute signal amplitude or number of experimental sampling points. The resulting global comparison is expressed through

\begin{equation}
R_{\mathrm{global}}
=
\frac{\sigma_{\gamma_\mathrm B}^{\mathrm{global}}}
{\sigma_{\gamma}^{\mathrm{global}}}.
\label{eq:pil_global_rmsd_ratio}
\end{equation}
For the six liquids considered, we obtain $R_{\mathrm{global}}\simeq 1.34$, indicating that the $\gamma_\mathrm B$-model has a 34\% larger global normalized RMSD than the conventional $\gamma$-model. %This comparison therefore provides a quantitative measure of the relative agreement of the two theoretical predictions with the experimental PIL signals.

% ------------------------------------------------------------
\section{\label{app:IAPWS}Numerical computation of $\gamma$ and $\gamma_\mathrm B$ for water}
% ------------------------------------------------------------

The adopted refractive index formulation for water
expresses the Lorentz-Lorenz function as~\cite{Harvey1998}
\begin{eqnarray}
  \frac{n^2\!-\!1}{n^2\!+\!2}
  \!=\! \bar\rho\!\left[
    a_0 + a_1\bar\rho + a_2\bar T
    + a_3\bar\lambda^2 \bar T
    +\frac{a_4}{\bar \lambda^2}\right.\nonumber\\
    +\left. \frac{a_5}{\bar\lambda^2-\bar\lambda_\mathrm{UV}^2}
    + \frac{a_6}{\bar\lambda^2-\bar\lambda_\mathrm{IR}^2}
    + a_7\bar\rho^2
    \right]\!,
  \label{eq:IAPWS}
\end{eqnarray}
with the values of the dimensionless $a_j$ parameters ($j=1,2,...,7$) shown in Table~\ref{tab:water_parameters}, %$a_0=0.244257733$, $a_1=9.74634476\cdot10^{-3}$,
%$a_2=-3.73234996\cdot10^{-3}$,
%$a_3=2.68678472\cdot10^{-4}$,
%$a_4=1.58920570\cdot10^{-3}$,
%$a_5=2.45934259\cdot10^{-3}$,
%$a_6=0.900704920$,
%$a_7=-1.666 6219\cdot 10^{-2}$,
and also the dimensionless denominator parameters $\bar\lambda_\mathrm{UV}=0.2292020$ and
$\bar\lambda_\mathrm{IR}=5.432937$. The reduced variables in the above equation are $\bar T = T/T^*$, $\bar \rho = \rho / \rho^*$ and $\bar \lambda = \lambda/\lambda^*$, and they relate the physical inputs $\lambda$~[$\upmu$m], $\rho$~[kg/m$^3$], $T$~[K] to the reference values $\lambda^*=0.589$~$\upmu$m, $\rho^*=1000$~kg/m$^3$, and $T^*=273.15$~K. Differentiating Eq.~\eqref{eq:IAPWS} with respect to
$\rho$ yields $\gamma = \rho\,\partial n^2/
\partial\rho$ analytically. The mixed derivative for $\gamma_\mathrm B$ then follows from converting the expression from wavelength dependence to frequency dependence through $\omega = 2\pi c/\lambda$.
\begin{table}[htb]
\centering
\caption{Parameters used for the calculation of $n (\lambda, T, \rho)$ in water~\cite{Harvey1998}.}
\label{tab:water_parameters}
\begin{tabular}{cc}
\hline
\hline
Symbol & Value\\
\midrule
$a_0$ & 0.244257733\\
$a_1$ & $9.74634476\times10^{-3}$ \\
$a_2$ & $-3.73234996\times10^{-3}$ \\
$a_3$ & $2.68678472\times10^{-4}$ \\
$a_4$ & $1.58920570\times10^{-3}$ \\
$a_5$ & $2.45934259\times10^{-3}$ \\
$a_6$ & 0.900704920 \\
$a_7$ & $-1.6666219\times10^{-2}$ \\
\hline
\hline
\end{tabular}
\end{table}
% ============================================================
\FloatBarrier

\section{Mechanical work in an adiabatically deformed dispersive cavity at fixed mode occupation}\label{app:cavity}

We consider a lossless, homogeneous, isotropic, nonmagnetic dielectric filling a one-dimensional Fabry–Pérot cavity of length $L$ and cross-sectional area $A$. The cavity boundaries are fixed, while a generalized mechanical coordinate $Q$ modifies the dielectric response $\varepsilon_r(\omega,Q)$. We assume negligible absorption and an adiabatic deformation, such that the occupation of the cavity mode remains constant. %In a dispersive medium, this occupation refers more precisely to the coupled electromagnetic–material normal mode.

The Hamiltonian of a single cavity mode with resonance frequency $\omega_c(Q)$ is~\cite{Aspelmeyer2014}
\begin{equation}
\hat H_{\mathrm{opt}}(Q)
=
\hbar\omega_c(Q)
\left(
\hat a^\dagger\hat a+\frac{1}{2}
\right),
\label{eq:app_cavity_H}
\end{equation}
where $\hbar$ is the reduced Planck constant and $\hat a^\dagger$ and $\hat a$ are the bosonic creation and annihilation operators, respectively. Neglecting the zero-point contribution, the optical energy for a mode occupation $N_\mathrm p=\langle\hat a^\dagger\hat a\rangle$ is
\begin{equation}
U_{\mathrm{opt}}(Q)=N_\mathrm p\hbar\omega_c(Q).
\label{eq:app_cavity_U}
\end{equation}

Since the occupation is conserved during the adiabatic deformation, the generalized force exerted by the optical mode on the mechanical coordinate is
\begin{equation}
\mathcal F_Q
=
-\left(\frac{\partial U_{\mathrm{opt}}}{\partial Q}\right)_{N_{\mathrm p}}
=
-N_\mathrm p\hbar\frac{\partial\omega_c}{\partial Q}.
\label{eq:app_cavity_force}
\end{equation}
Therefore, the mechanical work performed by the optical mode is
\begin{equation}
\delta W_{\mathrm{mech}}
=
\mathcal F_Q\,\delta Q
=
-\delta U_{\mathrm{opt}}.
\label{eq:app_cavity_work}
\end{equation}
Thus, in the absence of an external optical source or dissipation, the change in the energy of the cavity mode is directly balanced by the mechanical work.

We next express this result in terms of the Brillouin energy density. The resonance condition for the Fabry–Pérot cavity is

\begin{equation}
\frac{\omega_c n(\omega_c,Q)L}{c}=m\pi,
\label{eq:app_cavity_resonance}
\end{equation}
where $m$ is an integer. Differentiating Eq.~\eqref{eq:app_cavity_resonance} with respect to $Q$, at fixed $m$ and $L$, gives
\begin{equation}
\left[
n+\omega_c
\left(\frac{\partial n}{\partial\omega}\right)_Q
\right]
\frac{\partial\omega_c}{\partial Q}
+
\omega_c
\left(\frac{\partial n}{\partial Q}\right)_\omega
=0.
\label{eq:app_cavity_diff}
\end{equation}

Introducing the group index as
\begin{equation}
n_g
=
n+\omega
\left(\frac{\partial n}{\partial\omega}\right)_Q,
\label{eq:app_cavity_ng}
\end{equation}

the resonance-frequency variation becomes
\begin{equation}
\frac{\partial\omega_c}{\partial Q}
=
-\frac{\omega_c}{n_g}
\left(\frac{\partial n}{\partial Q}\right)_\omega.
\label{eq:app_cavity_omegaQ}
\end{equation}

Substituting this expression into Eq.~\eqref{eq:app_cavity_force}, we obtain
\begin{equation}
\mathcal F_Q
=
\frac{N\hbar\omega_c}{n_g}
\left(\frac{\partial n}{\partial Q}\right)_\omega
=
\frac{U_{\mathrm{opt}}}{n_g}
\left(\frac{\partial n}{\partial Q}\right)_\omega.
\label{eq:app_cavity_force_ng}
\end{equation}

To relate the mode energy to its electromagnetic fields, we use the Brillouin expression for the cycle-averaged energy of a lossless dispersive medium~\cite{Brillouin1921}
\begin{equation}
U_B
=
\frac{1}{4}
\int_V
\left[
\varepsilon_0
\frac{\partial(\omega\varepsilon_r)}{\partial\omega}
|\mathbf E_0|^2
+
\mu_0|\mathbf H_0|^2
\right]\,dV,
\label{eq:app_cavity_brillouin}
\end{equation}
where the fields are peak-amplitude phasors with time dependence $e^{-i\omega t}$. For the standing-wave mode, we take
\begin{align}
\mathbf E_0(z)
&=
\hat{\mathbf x}E_m\sin(kz),
\\
\mathbf H_0(z)
&=\hat{\mathbf y}
\frac{n}{Z_0}
E_m\cos(kz),
\label{eq:app_cavity_fields}
\end{align}
where $k=m\pi/L$ and $Z_0=\sqrt{\mu_0/\varepsilon_0}$ is the vacuum wave impedance, with $\mu_0$ denoting the vacuum magnetic permeability. Using
\begin{equation}
\int_0^L\sin^2(kz)\,dz
=
\int_0^L\cos^2(kz)\,dz
=
\frac{L}{2},
\label{eq:app_cavity_integrals}
\end{equation}
Eq.~\eqref{eq:app_cavity_brillouin} yields
\begin{align}
U_B
=
\frac{\varepsilon_0 AL|E_m|^2}{8}
\left[
\frac{\partial(\omega\varepsilon_r)}{\partial\omega}
+\varepsilon_r
\right].
\label{eq:app_cavity_UB}
\end{align}
Since $\varepsilon_r=n^2$, the expression in square brackets is $2n n_g$. Consequently,
\begin{equation}
U_B
=
\frac{\varepsilon_0 AL}{4}
n n_g|E_m|^2
=
\frac{\varepsilon_0}{2}n n_g
\int_V|\mathbf E_0|^2\,dV.
\label{eq:app_cavity_UB_ng}
\end{equation}

For a lossless cavity mode, the Brillouin energy is the total energy of the coupled electromagnetic–material normal mode. We can therefore identify $U_B=U_{\mathrm{opt}}=N_\mathrm p\hbar\omega_c$. Finally, substituting Eq.~\eqref{eq:app_cavity_UB_ng} into Eq.~\eqref{eq:app_cavity_force_ng}, and using
\begin{equation}
\left(\frac{\partial\varepsilon_r}{\partial Q}\right)_\omega
=
2n
\left(\frac{\partial n}{\partial Q}\right)_\omega,
\label{eq:app_cavity_epsQ}
\end{equation}

we arrive at
\begin{equation}
\mathcal F_Q
=
\frac{\varepsilon_0}{4}
\int_V
|\mathbf E_0|^2
\left(\frac{\partial\varepsilon_r}{\partial Q}\right)_\omega
\,dV.
\label{eq:app_cavity_final_force}
\end{equation}
Notice that this expression coincides with the contribution obtained by varying Lagrangian in Eq.~\eqref{eq:L0} with respect to $Q$. %In particular, the  groupindex factor entering the Brillouin energy cancels the corresponding factor in the resonance-frequency variation.

\FloatBarrier

\bibliography{Refs}

\end{document}